\documentclass[12pt]{article}
\usepackage{amssymb,amsthm,amsmath,latexsym}
\usepackage{url}
\usepackage{color}
\usepackage{comment}
\usepackage{lscape}
\usepackage{mathtools}
\usepackage{enumitem}
\newtheorem{thm}{Theorem}[section]
\newtheorem{prop}[thm]{Proposition}
\newtheorem{lem}[thm]{Lemma}
\newtheorem{cor}[thm]{Corollary}
\theoremstyle{remark}
\newtheorem{rem}[thm]{Remark}
\newcommand{\FF}{\mathbb{F}}
\newcommand{\ZZ}{\mathbb{Z}}

\newcommand{\CC}{\boldsymbol{C}}
\newcommand{\0}{\mathbf{0}}
\newcommand{\1}{\mathbf{1}}
\newcommand{\ww}{\omega}
\newcommand{\vv}{\omega^2}
\newcommand{\ph}{{\perp_H}}
\DeclareMathOperator{\wt}{wt}

\allowdisplaybreaks

\begin{document}

\title{On the number of equivalence classes of LCD codes of dimension $2$}

\author{
Masaaki Harada\thanks{
Research Center for Pure and Applied Mathematics,
Graduate School of Information Sciences,
Tohoku University, Sendai 980--8579, Japan.
email: \protect\url{mharada@tohoku.ac.jp}
}
and
Keito Yamaguchi\thanks{
Research Center for Pure and Applied Mathematics,
Graduate School of Information Sciences,
Tohoku University, Sendai 980--8579, Japan.
email: \protect\url{yamaguchi.keito.t5@dc.tohoku.ac.jp}
}
}

\maketitle

\begin{abstract}
Under the condition $n \ge 2d$,
we establish an explicit formula  
for the number of equivalence classes of 
ternary LCD $[n,2,d]$ codes with dual distances at least $2$, in terms of $d$.
Under the same condition, 
we also derive a corresponding formula for
quaternary Hermitian LCD $[n, 2,d]$ codes with Hermitian dual distances at least $2$.
\end{abstract}

\section{Introduction}

Linear complementary dual (LCD for short) 
codes are codes that intersect with their dual
trivially.
LCD codes were introduced by Massey~\cite{Massey}, who showed that they 
provide an optimal linear coding solution for the two-user binary adder channel. 
Extensive research has been conducted on LCD codes 
for both theoretical and practical purposes
(see, e.g., 
\cite{AH-C},
\cite{AH},
\cite{Bo},
\cite{BBO},
\cite{CG},
\cite{CMTQ},
\cite{CMTQP},
\cite{DKOSS},
\cite{GKLRW},
\cite{GOS},
\cite{HS}, 
\cite{HT},
\cite{I},
\cite{Massey}
and the references therein).
In particular, we highlight  the work by Carlet, Mesnager, Tang, Qi and 
Pellikaan~\cite{CMTQP},
who proved that every code over $\FF_q$
is equivalent to some (Euclidean) LCD code
for $q \ge 4$ and
every  code over $\FF_{q^2}$
is equivalent to some Hermitian LCD code
for $q \ge 3$, where $\FF_q$ denotes the finite field of order $q$.
This motivates the study of binary LCD codes, ternary LCD codes
and quaternary Hermitian LCD codes.

A fundamental problem is the classification of LCD $[n,k,d]$ 
codes for a given set of parameters $(n,k,d)$. 
Recently, significant progress has been made in this area
(see, e.g., \cite{AH-C}, \cite{AH}, \cite{BBO}, \cite{HS}, \cite{HT}, \cite{I} and the references given therein).
For instance, it has been shown that
all inequivalent binary (resp.\ ternary) LCD $[n, k]$ codes with dual distances $1$
are constructed from all inequivalent
binary (resp.\ ternary) LCD $[n-1, k]$ codes~\cite{AH-C}.
A similar construction holds for all inequivalent quaternary Hermitian LCD 
$[n, k]$ codes with Hermitian dual distances $1$~\cite{I}.
The number of equivalence classes of binary LCD $[n,2,d]$ codes 
with dual distances at least $2$ for a fixed $d$ under the condition $n \ge 2d$
was obtained in~\cite[Theorem~3.16]{HT}.
The aim of this paper is to extend this result to ternary LCD codes and 
quaternary Hermitian LCD codes.

The paper is organized as follows.
In Section~\ref{Sec:2}, 
we give some definitions, notation and basic results used in this paper.
In Section~\ref{Sec:Gen},
we investigate general properties of LCD codes of dimension $2$.
We also demonstrate that the number of equivalence classes 
of LCD $[n,2,d]$ codes behaves periodically with 
respect to $n$, laying the groundwork for the results in Sections~\ref{Sec:F3} and~\ref{Sec:F4}.
In Section~\ref{Sec:F3}, under the condition $n \ge 2d$,
we establish  an explicit formula for the number of equivalence classes of 
ternary LCD $[n,2,d]$ codes with dual distances at least $2$,  in terms of $d$ 
(Theorem~\ref{thm:mainF3}).
Finally, in Section~\ref{Sec:F4}, 
under the same condition $n \ge 2d$,
we also derive a corresponding formula for
quaternary Hermitian LCD $[n, 2,d]$ codes with Hermitian dual distances at least $2$
(Theorem~\ref{thm:mainF4}).

\section{Preliminaries}\label{Sec:2}
In this section, we give definitions, notation and basic results
used throughout this paper.

\subsection{Notation}

Throughout this paper, we use the following notation.
Let $\FF_q$ denote the finite field of order $q$, where $q$ is a prime power.
We take $\FF_3$ to be $\{ 0,1,2\}$, and
we take $\FF_4$ to be $\{ 0,1,\ww, \ww^2  \}$, where $\omega^2 = \omega +1$.
%
Let $\0_{n}$ and $\1_n$ denote the zero vector and the all-ones vector
of length $n$, respectively.
Let $A^T$  denote the transpose of a matrix $A$.
For any element $\alpha \in \FF_{q^2}$, its conjugate is
defined by $\overline{\alpha}=\alpha^q$.
For a matrix $A=(a_{ij})$ over $\FF_{q^2}$, 
its conjugate matrix is $\overline{A}=(\overline{a_{ij}})$.
In addition to ordinary sets, we also use multisets, which we denote by expressions such as 
$\{\{a, a, b\}\}$.

\subsection{Codes}
An $[n,k]$ \emph{code} $C$ over $\FF_q$
is a $k$-dimensional vector subspace of $\FF_q^n$.
Codes over $\FF_3$ and $\FF_4$ are called 
\emph{ternary} and \emph{quaternary}, respectively.
The parameters $n$ and $k$
are called the \emph{length} and \emph{dimension} of $C$, respectively.
A generator matrix of an $[n,k]$ code $C$ is a $k \times n$
matrix such that the rows of the matrix generate $C$.
The \emph{weight} $\wt(x)$ of a vector $x \in \FF_q^n$ is
the number of nonzero components of $x$.
A vector of $C$ is called a \emph{codeword} of $C$.
The minimum nonzero weight of all codewords in $C$ is called
the \emph{minimum weight} of $C$. An  $[n,k,d]$ code
is an $[n,k]$ code with minimum weight $d$.
The \emph{weight enumerator} of $C$
is given by the polynomial $\sum_{c \in C}y^{\wt(c)}$.
Two $[n,k]$ codes $C$ and $C'$ over $\FF_q$ are
\emph{equivalent}, denoted $C \cong C'$,
if there is an $n \times n$ monomial matrix $P$ over $\FF_q$ with
$C' = CP$, where $CP=\{ x P \mid x \in C\}$.

\subsection{Euclidean LCD codes and Hermitian LCD codes}

We define the standard inner product as follows:
\[
\langle x,y\rangle = \sum_{i=1}^{n} x_i {y_i}
\]
for $x=(x_1,x_2,\ldots,x_n)$ and $y=(y_1,y_2,\ldots,y_n) \in \FF_{q}^n$.
Then the \emph{Euclidean dual} code $C^{\perp}$  of an $[n,k]$ code $C$ over $\FF_q$
is defined as follows:
\begin{align*}
C^{\perp}&=
\{x \in \FF_q^n \mid \langle x,y\rangle = 0 \text{ for all } y \in C\}.
\end{align*}
For Euclidean dual codes, we often omit the term Euclidean.
The minimum weight of the (Euclidean) dual code $C^{\perp}$ of a code $C$ is called
the \emph{dual distance} of $C$.

In addition, 
we define the Hermitian  inner product for $\FF_{q^2}^n$ as follows:
\[
\langle x,y\rangle_H= \sum_{i=1}^{n} x_i \overline{y_i}
\]
for $x=(x_1,x_2,\ldots,x_n)$ and $y=(y_1,y_2,\ldots,y_n) \in \FF_{q^2}^n$.
The \emph{Hermitian dual} code $C^{\perp_H}$ of an $[n,k]$ code $C$ over $\FF_{q^2}$
is defined as follows:
\begin{align*}
C^{\perp_H}&=
\{x \in \FF_{q^2}^n \mid \langle x,y\rangle_H = 0 \text{ for all } y \in C\}.
\end{align*}
The minimum weight of the Hermitian dual code $C^{\perp_H}$ of a code $C$ is called
the \emph{Hermitian dual distance} of $C$.

A code $C$ of length $n$  is called
\emph{Euclidean linear complementary dual}  (Euclidean LCD for short)
if $C \cap C^{\perp} = \{\0_n\}$.
For Euclidean LCD codes, we often omit the term Euclidean.
A  code $C$ over $\FF_{q^2}$ is called
\emph{Hermitian linear complementary dual}  (Hermitian LCD for short)
if $C \cap C^{\perp_H} = \{\0_n\}$.

The following characterization gives a criterion for 
LCD codes (see~\cite[Proposition~1]{Massey})
and Hermitian LCD codes (see~\cite[Proposition~3.5]{GOS}).

\begin{lem}
Let $C$ be a code  over $\FF_q$ (resp.\ $\FF_{q^2}$).
Let $G$ be a generator matrix of $C$.
Then the following properties are equivalent:
\begin{enumerate}
\item $C$ is Euclidean LCD (resp.\ Hermitian LCD),
\item $C^{\perp}$ is  Euclidean LCD (resp.\ $C^{\perp_H}$ is  Hermitian LCD),
\item $G G^T$ (resp.\ $G \overline{G}^T$) is nonsingular.
\end{enumerate}
\end{lem}

Throughout this paper, 
the above lemma is frequently used without explicit mention.

\section{LCD codes of dimension $2$}\label{Sec:Gen}

In this section, 
we investigate general properties of LCD codes of dimension $2$.
We also demonstrate that the number of equivalence classes 
of LCD $[n,2,d]$ codes behaves periodically with 
respect to $n$, laying the groundwork for Theorems~\ref{thm:mainF3} and~\ref{thm:mainF4}.

The following lemma is trivial.

\begin{lem}
Let $C$ be a code over $\FF_{q^2}$.
Then $d(C^\perp)=1$ if and only if $d(C^\ph)=1$.
\end{lem}

For codes over $\FF_{q^2}$, we often consider the condition 
$d(C^\perp)\ge 2$ instead of $d(C^\ph)\ge 2$.

By considering equivalent codes,
we may assume without loss of generality that
an $[n,2,d]$ code $C$ over $\FF_q$ with $d(C^\perp)\ge 2$
has generator matrix of the following form:
\begin{equation}\label{eq:gmat}
G^{(n)}(a)=
\left(
\begin{array}{cccccccccccccccccccccccccccc}
1&1&\cdots & 1& 0 &0 & \cdots & 0\\
a_1&a_2&\cdots & a_{d}&  1& 1& \cdots & 1\\
\end{array}
\right),
\end{equation}
where $a=(a_1,a_2,\ldots,a_d)$.
We denote the code with generator matrix $G^{(n)}(a)$
by $C^{(n)}(a)$ throughout this paper.

\begin{lem}\label{lem:Y0}
Suppose that $n \ge 2d$.
Then $C^{(n)}(a)$ has minimum weight $d$.
\end{lem}
\begin{proof}
We denote $\FF_q$ by $\{0,1,\lambda_3,\lambda_4,\ldots,\lambda_q\}$.
Let $m_\alpha$ denote the number of indices $i$ with $a_i=\alpha$ for $\alpha \in \FF_q$,
where $a=(a_1,a_2,\ldots,a_d)$.
Let $r_1$ and $r_2$ denote the first and second rows of $G^{(n)}(a)$,
respectively.
Then we obtain that
\[
C^{(n)}(a)=\{\0_n\} \cup
\{x,\lambda_3x,\lambda_4x,\ldots,\lambda_qx \mid x \in X\},
\]
where
$
X= \{
r_1, r_2,
r_1+r_2\} \cup \{r_1+\lambda_i r_2 \mid i=3,4,\ldots,q\}$.
Thus, $C^{(n)}(a)$ has  the following weight enumerator:
\begin{equation}\label{eq:WE}
1+(q-1)y^d+ (q-1)y^{n-m_0}+ (q-1)y^{n-m_1}+\sum_{i=3}^q (q-1)y^{n-m_{\lambda_i}}.
\end{equation}
By the definition of $m_i$, we have that $m_i \le d$.
Since $n \ge 2d$, it follows that
\[
n-m_i \ge n-d \ge d.
\]
This completes the proof.
\end{proof}

Since we deal with the case where the minimum weight of $C^{(n)}(a)$ is $d$, 
we henceforth assume that $n \ge 2d$.
We state this explicitly when necessary, but may otherwise omit it.

The following proposition provides fundamental groundwork  for 
Theorems~\ref{thm:mainF3} and~\ref{thm:mainF4}.

\begin{prop}\label{prop:Y1}
Suppose that $n \ge 2d$.
Then there exists a one-to-one correspondence between 
equivalence classes of 
$[n,2,d]$ codes $C$ over $\FF_q$ with $d(C^\perp) \ge 2$ 
and 
equivalence classes of 
$[n+1,2,d]$ codes $\widehat{C}$ over $\FF_q$ with $d(\widehat{C}^\perp) \ge 2$.
\end{prop}

\begin{proof}
Let $a$ and $a'$ be vectors of $\FF_q^d$.
Let $C$ and $C'$ be the $[n,2,d]$ codes $C^{(n)}(a)$ and $C^{(n)}(a')$,
respectively.
Let  $\widehat{C}$ and $\widehat{C'}$ be the $[n+1,2,d]$ codes
$C^{(n+1)}(a)$ and $C^{(n+1)}(a')$,
respectively.
It is sufficient to show that
$C \cong C'$ if and only if $\widehat{C} \cong \widehat{C'}$.

\smallskip
\noindent
($\Leftarrow$)
Assume that $\widehat{C} \cong \widehat{C'}$.
We may assume without loss of generality that
$\widehat{C}$ and $\widehat{C'}$ have generator matrices
$G^{(n+1)}(a)$ and $G^{(n+1)}(a')$ given in~\eqref{eq:gmat}, respectively.
Then there exist a nonsingular matrix $A$ and 
a monomial matrix $M$
such that
\[
AG^{(n+1)}(a)M=G^{(n+1)}(a').
\]
Hence, 
there exist $\alpha_1,\alpha_2,\dots,\alpha_{n+1-d}\in\FF_q \setminus\{0\}$
and some columns $c_1^T,c_2^T,\dots,c_{n+1-d}^T$ of $G^{(n+1)}(a)$
satisfying the following condition:
\begin{equation}\label{eq:Y1-1}
\alpha_iAc_i^T=(0,1)^T\ (i=1,2,\dots, n+1-d).
\end{equation}

Suppose that $(1,a_1)^T, (0,1)^T \in \{c_1^T,c_2^T,\dots,c_{n+1-d}^T\}$.
Here we may assume without loss of generality that $c_1^T=(1,a_1)^T$ and $c_2^T=(0,1)^T$.
From~\eqref{eq:Y1-1},  we have that 
\[
\alpha_1A(1,a_1)^T=(0,1)^T=\alpha_2A(0,1)^T.
\]
This yields that $(1,a_1)^T=\alpha_1^{-1}\alpha_2(0,1)^T$,
which is a contradiction.
By applying the same argument to any of $(1,a_2)^T, (1,a_3)^T,\dots, (1,a_d)^T$ 
in place of $c_1^T$,  we conclude that either
\begin{equation}\label{eq:Y1-2}
\begin{aligned}
\{c_1^T,c_2^T,\dots,c_{n+1-d}^T\}&=\{(0,1)^T\} \text{ or }\\
\{\{c_1^T,c_2^T,\dots,c_{n+1-d}^T\}\}&\subset \{\{(1,a_1)^T,(1,a_2)^T,\dots,(1,a_d)^T\}\},
\end{aligned}
\end{equation}
noting that $\{\{c_1^T,c_2^T,\dots,c_{n+1-d}^T\}\}$ denotes the multiset of
$c_1^T,c_2^T,\dots,c_{n+1-d}^T$.
However, 
the second relation in~\eqref{eq:Y1-2} cannot occur since $n \ge 2d$.
Furthermore, for any $i,j$ with $1 \le i < j \le n+1-d$, 
from~\eqref{eq:Y1-1} we have that 
\[
\alpha_i A c_i^T = (0,1)^T = \alpha_j A c_j^T,
\] 
which yields that $\alpha_i  c_i^T = \alpha_j c_j^T$. 
From~\eqref{eq:Y1-2},  comparing the entries of $c_i^T$ and $c_j^T$, 
we have that $\alpha_i = \alpha_j$. 
We denote $\alpha_i$ by $\alpha$.
Since $\alpha  c_i^T = \alpha c_j^T$, we have that $c_i^T = c_j^T$. 
Hence, we have that 
\[
c_1^T=c_2^T=\cdots=c_{n+1-d}^T=(0,1)^T.
\]
Therefore, since $\alpha A(0,1)^T=(0,1)^T$,
we may assume without loss of generality that $\alpha$ is
the $(n+1,n+1)$-entry of $M$.
Let $M'$ be the matrix obtained from $M$ by deleting the last row and column.
Then we have that $AG^{(n)}(a)M'=G^{(n)}(a')$.
This gives that $C \cong C'$.


\smallskip
\noindent
($\Rightarrow$)
Conversely, assume that $C \cong C'$.
We may assume without loss of generality that
$C$ and $C'$ have generator matrices $G^{(n)}(b)$ and $G^{(n)}(b')$
given in~\eqref{eq:gmat}, respectively,
where $b=(b_1,b_2,\ldots,b_d)$ and $b'=(b_1',b'_2,\ldots,b_d') \in \FF_q^d$.
Since $C \cong C'$,
there exist a nonsingular matrix $B$ and 
a monomial matrix $N$
such that
\[
BG^{(n)}(b)N=G^{(n)}(b').
\]
By an argument similar to the above,
there exist $\beta\in\FF_q \setminus\{0\}$
and some columns $s_1^T,s_2^T,\dots,s_{n-d}^T$ of $G^{(n)}(b)$
satisfying the following condition:
\[
\beta Bs_i^T=(0,1)^T\ (i=1,2,\dots,n-d).
\]
Furthermore, we obtain that either
\begin{align*}
\{s_1^T,s_2^T,\dots,s_{n-d}^T\}&=\{(0,1)^T\} \text{ or }\\
\{\{s_1^T,s_2^T,\dots,s_{n-d}^T\}\}&\subset \{\{(1,b_1)^T,(1,b_2)^T,\dots,(1,b_d)^T\}\}.
\end{align*}
\begin{itemize}
\item[(i)]  Suppose that $n>2d$.
Since $d< n-d$, by an argument similar to the above, we have that
\[
s_1^T=s_2^T=\cdots=s_{n-d}^T=(0,1)^T.
\]
Consider the following monomial matrix:
\[
N'=
\left(
\begin{array}{cc}
N& \0_n^T\\
\0_n&\beta \\
\end{array}
\right).
\]
Since  $\beta B(0,1)^T=(0,1)^T$,
we have that $BG^{(n+1)}(b)N'=G^{(n+1)}(b')$.
This gives that $\widehat{C} \cong \widehat{C'}$.

\item[(ii)]Suppose that $n=2d$.
If $\{s_1^T,s_2^T,\dots,s_{n-d}^T\}=\{(0,1)^T\}$, then
the argument proceeds in the same manner as in (i).
Suppose that 
\[
\{\{s_1^T,s_2^T,\dots,s_{n-d}^T\}\}\subset \{\{(1,b_1)^T,(1,b_2)^T,\dots,(1,b_d)^T\}\}.
\]
By an argument similar to the above, we have that
\[
b_1=b_2=\cdots=b_d.
\]
Furthermore, since the remaining $d$ columns $(0,1)^T$ of $G^{(n)}(b)$ must 
be mapped to the $d$ columns $(1,b'_i)^T$ of $G^{(n)}(b')$,
there exist $\beta_1,\beta_2,\dots,\beta_d\in\FF_q \setminus\{0\}$
with $\beta_iB(0,1)^T=(1,b'_i)^T$ for $i$ with $1\le i\le d$.
For any $i,j$ with $1\le i< j\le d$, 
we have that $\beta_i=\beta_j$
since 
\[
\beta_i^{-1}(1,b'_i)^T=B(0,1)^T=\beta_j^{-1}(1,b'_j)^T.
\]
This gives  that $b'_i=b'_j$.
Therefore, we have that
\begin{align*}
G^{(n+1)}(b)&=
\left(\begin{array}{cccccccccc}
1& 1& \cdots & 1 & 0 &0 & \cdots & 0\\
b_1&b_1& \cdots & b_1 & 1& 1 & \cdots &  1\\
\end{array}\right)\text{ and}\\
G^{(n+1)}(b')&=
\left(\begin{array}{cccccccccc}
1 &1 & \cdots & 1 & 0 &0 & \cdots &  0\\
b'_1 &b'_1 & \cdots & b'_1 & 1& 1 & \cdots &  1\\
\end{array}\right).
\end{align*}
Since it holds that
\[
\left(\begin{array}{cc}
1 & 0 \\ 
b'_1 - b_1 & 1
\end{array}\right)
G^{(n+1)}(b)=G^{(n+1)}(b'),
\]
we have that $\widehat{C} \cong \widehat{C'}$.
\end{itemize}
This completes the proof.
\end{proof}

From now on, we concentrate on
ternary LCD $[n,2,d]$ codes and quaternary Hermitian LCD $[n,2,d]$ codes.
Throughout this paper, we denote 
a complete set of representatives of all equivalence classes of 
ternary LCD $[n,2,d]$ codes $C$ with $d(C^\perp) \ge 2$ and
quaternary Hermitian LCD $[n, 2,d]$ codes $C$ with $d(C^\ph) \ge 2$
by $\CC_3(n,d)$ and $\CC_4^H(n,d)$, respectively.

\begin{cor}
Suppose that $n \ge 2d$. Then the following statements hold.
\begin{enumerate}
\item
$|\CC_3(n,d)|=|\CC_3(n+3,d)|$.
\item
$|\CC_4^H(n,d)|=|\CC_4^H(n+2,d)|$.
\end{enumerate}
\end{cor}
\begin{proof}
The claim follows immediately from the above proposition and 
the construction of $C^{(n)}(a)$.
\end{proof}

From  the construction of $C^{(n)}(a)$, we have 
not only that 
$|\CC_3(n,d)|=|\CC_3(n+3,d)|$
(resp.\ $|\CC_4^H(n,d)|=|\CC_4^H(n+2,d)|$)
but also that there exists a one-to-one correspondence between 
$\CC_3(n,d)$ and $\CC_3(n+3,d)$
(resp.\ $\CC_4^H(n,d)$ and $\CC_4^H(n+2,d)$)
explicitly.

For (ii)  of the above corollary,
we obtain a stronger relation in the special case where $d$ is even.

\begin{prop}
Suppose that $n \ge 2d$ and $d$ is even.
Then
\[
|\CC_4^H(n,d)|=|\CC_4^H(n+1,d)|.
\]
\end{prop}
\begin{proof}
Let $C$  and $C'$ be a quaternary $[n,2,d]$ code and
a quaternary $[n+1,2,d]$ code with the following generator matrices:
\[
G=
\left(\begin{array}{cccccccccc}
1&1& \cdots & 1 & 0&0 & \cdots & 0 \\
a_1&a_2& \cdots & a_d & 1& 1 & \cdots & 1 \\
\end{array}\right) \text{ and }
G'=
\left(\begin{array}{cccccccccc}
G& &
\begin{array}{cccccccccc}
0 \\
1 
\end{array}
\end{array}\right),
\]
respectively.
By Proposition~\ref{prop:Y1}, it is sufficient to show that
$C$ is Hermitian LCD if and only if $C'$ is Hermitian LCD.
We define $\nu(n,d) \in \FF_4$ as follows:
$\nu(n,d)=0$ if $n-d$ is even and $\nu(n,d)=1$ otherwise.
Since $d$ is even, we have that
\begin{align*}
|G \overline{G}^T|
&=
\left|\begin{array}{cc}
0 & \sum_{i=1}^d \overline{a_i} \\
\sum_{i=1}^d a_i &\sum_{i=1}^d a_i^3+\nu(n,d)
\end{array}\right|
\\
&=
\left|\begin{array}{cc}
0 & \sum_{i=1}^d \overline{a_i} \\
\sum_{i=1}^d a_i &\sum_{i=1}^d a_i^3+\nu(n,d)+1
\end{array}\right|
=
|G' \overline{G'}^T|.
\end{align*}
This completes the proof.
\end{proof}

The above proof gives  not only that $|\CC_4^H(n,d)|=|\CC_4^H(n+1,d)|$
but also that there exists a one-to-one correspondence between 
$\CC_4^H(n,d)$ and $\CC_4^H(n+1,d)$ explicitly.

In Sections~\ref{Sec:F3} and~\ref{Sec:F4}, we give explicit formulas
for $|\CC_3(n,d)|$ and $|\CC_4^H(n,d)|$, respectively,
in terms of $d$, under the condition $n \ge 2d$.

\section{Ternary LCD codes of dimension $2$}\label{Sec:F3}


The aim of this section is to establish the following theorem.

\begin{thm}\label{thm:mainF3}
Suppose that $n \ge 2d$. 
Then 
\[
|\CC_3(n,d)|=
\begin{cases}
\frac{d(d+3)}{18}        &\text{if } d \equiv 0 \pmod 3,\\
\frac{(d+2)(d+5)}{18} &\text{if } n \not\equiv 1 \pmod 3 \text{ and } d \equiv 1 \pmod 3,\\
\frac{(d+1)(d+4)}{18} &\text{if } n \not\equiv 1 \pmod 3 \text{ and } d \equiv 2 \pmod 3,\\
2 \left\lfloor \frac{(d+2)^2}{36} \right\rfloor &\text{if } n \equiv 1 \pmod 3 \text{ and } d \equiv 1 \pmod 3,\\
2 \left\lfloor \frac{(d+4)^2}{36} \right\rfloor  &\text{if } n \equiv 1 \pmod 3 \text{ and } d \equiv 2 \pmod 3.
\end{cases}
\]
\end{thm}

To prepare for the proof, we first collect several preliminary results.
Since we deal with the case where the minimum weight of $C^{(n)}(a)$ is $d$,
we henceforth assume that $n \ge 2d$ (see Lemma~\ref{lem:Y0}).
We state this explicitly when necessary, but may otherwise omit it.
We may assume without loss of generality that
a ternary LCD $[n,2,d]$ code $C$ with $d(C^\perp)\ge 2$
has generator matrix $G^{(n)}(a)$ given in~\eqref{eq:gmat},
where $a=(a_1,a_2,\ldots,a_d) \in \FF_3^d$.
Let $m_0, m_1$ and $m_2$ denote the numbers
of indices $i$ with $a_i=0,1$ and $2$, respectively.
We denote the code $C^{(n)}(a)$ by $C(m_0, m_1, m_2)$.
We also denote the weight enumerator of $C(m_0, m_1, m_2)$
by $W(m_0, m_1, m_2)$.
From~\eqref{eq:WE}, we have that
\[
W(m_0, m_1, m_2)=
1+2y^d+ 2y^{n-m_0}+ 2y^{n-m_1}+2y^{n-m_2}.
\]
Recall that $\{\{m_0, m_1, m_2\}\}$ denotes the multiset of $m_0, m_1$ and $m_2$.

\begin{lem}\label{lem:3-1}
If $\{\{m_0, m_1, m_2\}\} \ne \{\{m'_0, m'_1, m'_2\}\}$,
then
\[
C(m_0, m_1, m_2) \not\cong  C(m'_0, m'_1, m'_2).
\]
\end{lem}
\begin{proof}
Since
$\{\{m_0, m_1, m_2\}\} \ne \{\{m'_0, m'_1, m'_2\}\}$,
we have that
\[
W(m_0, m_1, m_2) \ne W(m'_0, m'_1, m'_2).
\]
The result follows.
\end{proof}

For the following matrix
\[
M=
\left(\begin{array}{cccccccc}
1&1&1&0\\
0&1&2&1
\end{array}\right),
\]
we list in Table~\ref{Tab:AM3}
the products $AM$ for a certain collection of $5$ $2 \times 2$ matrices $A$.
The set of column permutations induced by these $5$ matrices $A$, 
along with the identity matrix, 
forms a group isomorphic to the symmetric group of degree $3$.
Therefore, we obtain the following:

\begin{lem}\label{lem:3-2}
Let $S_3$ be the symmetric group on $\{0, 1, 2\}$.
For any permutation $\sigma \in S_3$, 
\[
C(m_0, m_1, m_2)
\cong 
C(m_{\sigma(0)}, m_{\sigma(1)}, m_{\sigma(2)}).
\]
\end{lem}

\begin{table}[thb]
\caption{Matrices $A$ and $AM$}
\label{Tab:AM3}
\centering
\medskip
{\small
\begin{tabular}{c|c||c|c}
\noalign{\hrule height1pt}
$A$ & $AM$ & $A$ & $AM$ \\
\hline
$
\left(\begin{array}{cc}1&0\\2&2\end{array}\right)$&
$\left(\begin{array}{cccc}
1&1&1&0\\2&1&0&2\end{array}\right)$&
$
\left(\begin{array}{cc}1&0\\1&2\end{array}\right)$&
$\left(\begin{array}{cccc}
1&1&1&0\\1&0&2&2\end{array}\right)$\\
$
\left(\begin{array}{cc}1&0\\0&2\end{array}\right)$&
$\left(\begin{array}{cccc}
1&1&1&0\\0&2&1&2\end{array}\right)$&
$
\left(\begin{array}{cc}1&0\\1&1\end{array}\right)$&
$\left(\begin{array}{cccc}
1&1&1&0\\1&2&0&1\end{array}\right)$\\
$
\left(\begin{array}{cc}1&0\\2&1\end{array}\right)$&
$\left(\begin{array}{cccc}
1&1&1&0\\2&0&1&1\end{array}\right)$&\\
\noalign{\hrule height1pt}
\end{tabular}
}
\end{table}

For a positive integer $m$,
we define a total order $\le_m$ on the set $\ZZ_{\ge 0}$
of non-negative integers as follows. 
For $a,b \in \ZZ_{\ge 0}$, 
let $r_a$ and $r_b$ denote the remainders when
$a$ and $b$ are divided by $m$, respectively. 
We define
\[
a \le_m b
\]
if and only if 
$r_a < r_b$  or both
$r_a = r_b$ and $a \le b$.

By Lemmas~\ref{lem:3-1} and~\ref{lem:3-2},
we have the following:

\begin{lem}\label{lem:3-3}
If 
$
(m_0, m_1, m_{2}) \ne (m_{\sigma(0)}', m_{\sigma(1)}', m_{\sigma(2)}')
$
for all permutations $\sigma \in S_3$, then
\[
C(m_0, m_1, m_2) \not\cong C(m_0', m_1', m_2').
\]
\end{lem}

We determine a necessary and sufficient condition for $C(m_0,m_1,m_2)$
to be LCD.

\begin{lem}\label{lem:3-4}
$C(m_0,m_1,m_2)$ is LCD if and only if
\[
d(n - d) + m_0m_1 + m_1m_2 + m_2m_0 \not \equiv 0 \pmod 3.
\]
\end{lem}
\begin{proof}
For a non-negative integer $t$,
we define $\nu(t) \in \FF_3$ as follows:
$\nu(t)=0,1$ and $2$ if $t \equiv 0,1$ and $2 \pmod 3$, respectively.
Then we have that
\begin{equation*}
\begin{aligned}
|G^{(n)}(a)G^{(n)}(a)^T|&=
\left|
\begin{array}{cccccccccccccccccccccccccccc}
\nu(d) & \nu(m_1)+2\nu(m_2) \\
\nu(m_1)+2\nu(m_2) &\nu(m_1+m_2+n-d)\\
\end{array}
\right|
\\&=
\nu(d(m_1+m_2+n-d)-(m_1-m_2)^2)
\\&=
\nu(d(n - d) + m_0m_1 + m_1m_2 + m_2m_0).
\end{aligned}
\end{equation*}
The result follows.
\end{proof}

For a non-negative integer $t$, we define the number $H(t)$ as follows:
\[
H(t)=\left|\{(x,y,z)\in\mathbb{Z}_{\ge0}^3\mid x\le y,\ x+y+z=t\}\right|.
\]
We give several elementary facts about $H(t)$.

\begin{lem}\label{lem:3-5}
For a non-negative integer $t$, 
$$
H(t) = \left\lfloor \frac{(t+2)^2}{4} \right\rfloor.$$
\end{lem}
\begin{proof}
It is easy to see that
\[
H(t)=\sum_{u=0}^{t} \left( \left\lfloor \frac{u}{2} \right\rfloor + 1 \right).
\]
Thus, it is sufficient to show that
\[
\sum_{u=0}^{t} \left( \left\lfloor \frac{u}{2} \right\rfloor + 1 \right) 
= \left\lfloor \frac{(t+2)^2}{4} \right\rfloor.
\]

Suppose that $t = 2k$.
Then we have that
$$\sum_{u=0}^{2k} \left\lfloor \frac{u}{2} \right\rfloor 
= 2 \sum_{m=0}^{k-1} m + k = 2 \left( \frac{(k-1)k}{2} \right) + k 
= k^2.$$
Then we have that
\begin{align*}
\sum_{u=0}^{t} \left( \left\lfloor \frac{u}{2} \right\rfloor + 1 \right) 
&= (k+1)^2, \\
\left\lfloor \frac{(t+2)^2}{4} \right\rfloor
= \left\lfloor \frac{(2k+2)^2}{4} \right\rfloor
 &= (k+1)^2.
\end{align*}
The proof for odd $t$ proceeds in the same manner.
\end{proof}

\begin{lem}\label{lem:3-6}
For a non-negative integer $t$, 
$$H(t) + H(t-1) = \frac{(t+1)(t+2)}{2},$$
where we set $H(-1)=0$ for convenience.  
\end{lem}
\begin{proof}
By Lemma~\ref{lem:3-5},
we have that
\[
H(t) + H(t-1) =
\left\lfloor \frac{(t+2)^2}{4} \right\rfloor + \left\lfloor \frac{(t+1)^2}{4} \right\rfloor = \frac{(t+1)(t+2)}{2}.
\]
The result follows.
\end{proof}


We are now ready to give the proof of Theorem~\ref{thm:mainF3}.

\begin{proof}
Suppose that $n\ge 2d$.
We denote $m_0m_1+m_1m_2+m_2m_0$ by $q$.
Let
\begin{align*}
N_3(n, d) = &\left| \left\{ (m_0, m_1, m_2) \in \mathbb{Z}_{\ge 0}^3 
\;\middle|\; 
\begin{array}{l} 
m_0 \le_3 m_1 \le_3 m_2, \\ 
m_0,m_1,m_2\le n-d, \\ 
m_0 + m_1 + m_2 = d, \\ 
q\not\equiv d(d-n) \pmod 3 
\end{array} \right\} \right|.
\end{align*}
By Lemmas~\ref{lem:3-2}, \ref{lem:3-3} and~\ref{lem:3-4},
we have that
\[
|\CC_3(n,d)|=N_3(n,d).
\]
Thus, it remains to express $N_3(n,d)$ in terms of $d$.

Suppose that
\begin{align*}
&m_0 \le_3 m_1 \le_3 m_2,
m_0 + m_1 + m_2 = d\text{ and }
q \not\equiv d(d-n) \pmod 3.
\end{align*}
Since $n\ge 2d$ and $m_i\le d$, the condition $m_i\le n-d$ follows directly.
Let
\[
m_i \equiv r_i \pmod 3,
\]
where $r_i \in \{0,1,2\}$ for $i=0,1,2$.
Then we have that 
\[
(r_0,r_1,r_2)\in
\left\{
\begin{array}{l}
(0,0,0),(0,0,1),(0,0,2),(0,1,1),(0,1,2),\\
(0,2,2),(1,1,1),(1,1,2),(1,2,2),(2,2,2)
\end{array}
\right\}.
\]
We determine all triples $(m_0, m_1, m_2)$ satisfying 
$m_0 + m_1 + m_2 = d$ and $q \not\equiv d(d-n) \pmod 3$.
\begin{itemize}
\item[(i)]
Suppose that $d\equiv 0\pmod 3$.
Then $d(d-n) \equiv 0$  holds automatically.
Since 
$m_0 + m_1 + m_2 \equiv 0 \pmod 3$ and $q \not\equiv 0\pmod 3$,
we have that 
\[
(r_0,r_1,r_2)=(0,1,2).
\]
Thus, write $d=3s$, $m_0=3x, m_1=3y+1$ and $m_2=3z+2$.
Since $m_0+m_1+m_2=3s$, we have that $x+y+z=s-1$.
Therefore, we have that
\begin{equation}\label{eq:3-1}
\begin{aligned}
N_3(n,3s) &= |\{(m_0, m_1, m_2) \in \mathbb{Z}_{\ge 0}^3 
\mid
\\ & \qquad (r_0, r_1, r_2)=(0,1,2), m_0+m_1+m_2=3s\}| \\&
=|\{(x, y, z) \in \mathbb{Z}_{\ge 0}^3 
\mid x+y+z=s-1\}| \\&
= \binom{s+1}{2}.
\end{aligned}
\end{equation}

\item[(ii)]
Suppose that $d\equiv 1\pmod 3$.
Then we have that 
\[
d(d-n)\equiv
\begin{cases}
1 \pmod 3       &\text{if } n \equiv 0 \pmod 3,\\
0 \pmod 3&\text{if } n \equiv 1 \pmod 3,\\
2 \pmod 3 &\text{if } n \equiv 2 \pmod 3.
\end{cases}
\]
Since 
$m_0 + m_1 + m_2 \equiv 1 \pmod 3$ and $q \not\equiv d(d-n)\pmod 3$,
we have that 
\[
(r_0,r_1,r_2)\in
\begin{cases}
\{(0,0,1),(1,1,2)\}    &\text{if } n \equiv 0 \pmod 3,\\
\{(0,2,2),(1,1,2)\} &\text{if } n \equiv 1 \pmod 3,\\
\{(0,0,1),(0,2,2)\}  &\text{if } n \equiv 2 \pmod 3.
\end{cases}
\]
Since $d\equiv 1\pmod 3$, write $d=3s+1$.

We consider the case $(r_0,r_1,r_2)=(0,0,1)$.
Thus, write $m_0=3x, m_1=3y$ and $m_2=3z+1$.
Since $m_0+m_1+m_2=d$, we have that $x+y+z=s$.
Therefore, we obtain that
\begin{align*}
&| \{ (m_0, m_1, m_2) \in \mathbb{Z}_{\ge 0}^3 
\mid
\\&
m_0 \le m_1,
(r_0, r_1, r_2)=(0,0,1),
m_0+m_1+m_2=3s+1
\} | \\
&=
|\{(x, y, z) \in \mathbb{Z}_{\ge 0}^3 
\mid x+y+z=s, x\le y\}| \\
&=H(s).
\end{align*}
Similarly, for $(r_0,r_1,r_2)=(1,1,2),(0,2,2)$,
we obtain that
\begin{align*}
&| \{ (m_0, m_1, m_2) \in \mathbb{Z}_{\ge 0}^3 
\mid
\\&
m_0 \le m_1,
(r_0, r_1, r_2)=(1,1,2),
m_0+m_1+m_2=3s+1
\} | \\
&=
|\{(x, y, z) \in \mathbb{Z}_{\ge 0}^3 
\mid x+y+z=s-1, x\le y\}| \\
&=H(s-1),
\\
&| \{ (m_0, m_1, m_2) \in \mathbb{Z}_{\ge 0}^3 
\mid
\\&
m_1 \le m_2,
(r_0, r_1, r_2)=(0,2,2),
m_0+m_1+m_2=3s+1
\} | \\
&=
|\{(x, y, z) \in \mathbb{Z}_{\ge 0}^3 
\mid x+y+z=s-1, x\le y\}| \\
&=H(s-1).
\end{align*}
Hence, we have that
\[
N_3(n,3s+1)=
\begin{cases}
H(s)+H(s-1)  &\text{if } n \equiv 0,2 \pmod 3,\\
2H(s-1)  &\text{if } n \equiv 1 \pmod 3.
\end{cases}
\]
Then, by Lemmas~\ref{lem:3-5} and~\ref{lem:3-6} we obtain that
\begin{equation}\label{eq:3-2}
N_3(n,d)=
\begin{cases}
\frac{(d+2)(d+5)}{18}  &\text{if } n \equiv 0,2 \pmod 3,\\
2\left\lfloor \frac{(d+2)^2}{36} \right\rfloor  &\text{if } n \equiv 1 \pmod 3.
\end{cases}
\end{equation}

\item[(iii)]
Suppose that $d\equiv 2\pmod 3$.
Then we have that 
\[
d(d-n)\equiv
\begin{cases}
1 \pmod 3       &\text{if } n \equiv 0 \pmod 3,\\
2 \pmod 3&\text{if } n \equiv 1 \pmod 3,\\
0 \pmod 3 &\text{if } n \equiv 2 \pmod 3.
\end{cases}
\]
Since
$m_0 + m_1 + m_2 \equiv 2 \pmod 3$ and $q \not\equiv d(d-n)\pmod 3$,
we have that
\[
(r_0,r_1,r_2)\in
\begin{cases}
\{(0,0,2),(1,2,2)\}    &\text{if } n \equiv 0 \pmod 3,\\
\{(0,0,2),(0,1,1)\} &\text{if } n \equiv 1 \pmod 3,\\
\{(0,1,1),(1,2,2)\}  &\text{if } n \equiv 2 \pmod 3.
\end{cases}
\]
Since $d\equiv 2\pmod 3$, write $d=3s+2$.
By an argument similar to that of (ii), we obtain that
\begin{align*}
&|\{ (m_0, m_1, m_2) \in \mathbb{Z}_{\ge 0}^3 
\mid
\\&
m_0 \le m_1,
(r_0, r_1, r_2)=(0,0,2),
m_0+m_1+m_2=3s+2
\} | \\
&=
|\{(x, y, z) \in \mathbb{Z}_{\ge 0}^3 
\mid x+y+z=s, x\le y\}| \\
&=H(s),\\
&|\{ (m_0, m_1, m_2) \in \mathbb{Z}_{\ge 0}^3 
\mid
\\&
m_1 \le m_2,
(r_0, r_1, r_2)=(1,2,2),
m_0+m_1+m_2=3s+2
\} | \\
&=
|\{(x, y, z) \in \mathbb{Z}_{\ge 0}^3 
\mid x+y+z=s-1, x\le y\}| \\
&=H(s-1), \\
&|\{(m_0, m_1, m_2) \in \mathbb{Z}_{\ge 0}^3 
\mid
\\
&m_1 \le m_2,
(r_0, r_1, r_2)=(0,1,1), m_0+m_1+m_2=3s+2\}| \\
&=
|\{(x, y, z) \in \mathbb{Z}_{\ge 0}^3 
\mid x+y+z=s, x\le y\}| \\
&=H(s).
\end{align*}
Hence, we have that
\[
N_3(n,3s+2)=
\begin{cases}
H(s)+H(s-1)  &\text{if } n \equiv 0,2 \pmod 3,\\
2H(s)  &\text{if } n \equiv 1 \pmod 3.
\end{cases}
\]
Then, by Lemmas~\ref{lem:3-5} and~\ref{lem:3-6} we obtain that
\begin{equation}\label{eq:3-3}
N_3(n,d)=
\begin{cases}
\frac{(d+1)(d+4)}{18}  &\text{if } n \equiv 0,2 \pmod 3,\\
2\left\lfloor \frac{(d+4)^2}{36} \right\rfloor  &\text{if } n \equiv 1 \pmod 3.
\end{cases}
\end{equation}
\end{itemize}

Finally, from~\eqref{eq:3-1}--\eqref{eq:3-3}, 
we obtain the expression claimed in Theorem~\ref{thm:mainF3}.
This completes the proof.
\end{proof}


The argument in this section gives not only $|\CC_3(n,d)|$
but also a method for explicitly constructing $\CC_3(n,d)$.

\section{Quaternary Hermitian LCD codes of dimension $2$}\label{Sec:F4}

In the previous section, we determined $|\CC_3(n,d)|$ for $n \ge 2d$.
The key point was that no two inequivalent ternary LCD $[n,2,d]$ codes 
have the same weight 
enumerator, and thus the determination was carried out by counting the number of 
distinct weight enumerators.
The situation is different in the quaternary case, 
since there exist inequivalent quaternary Hermitian LCD $[n,2,d]$
codes with  the same weight enumerator.

The aim of this section is to establish the following theorem.

\begin{thm}\label{thm:mainF4}
Suppose that $n \ge 2d$. 
Then 
\[
|\CC_4^H(n,d)|=
\begin{cases}
\frac{d(d+4)(d+8)}{192}+\frac{(d-4)d(d+4)}{192} & \text{ if } d \equiv 0 \pmod 4, \\
\frac{(d+2)(d+4)(d+6)}{192}+\frac{(d-2)d(d+2)}{192} & \text{ if } d \equiv 2 \pmod 4, \\
\left\lfloor \frac{d^3 + 12d^2 + 33d + 54}{288} \right\rfloor
+\left\lfloor \frac{d^3 -6d^2 -3d + 72}{288} \right\rfloor
& \begin{array}{l} 
\text{if } d \equiv 1 \pmod 2, \\
\text{and } n \equiv 1 \pmod 2, 
\end{array}\\
\left\lfloor \frac{d^3+18d^2+93d+176}{288} \right\rfloor+\left\lfloor \frac{d^3-15d+50}{288} \right\rfloor
& \begin{array}{l} 
\text{if } d \equiv 1 \pmod 2, \\
\text{and } n \equiv 0 \pmod 2.
\end{array}
\end{cases}
\]
\end{thm}

\begin{rem}
The values $|\CC_4^H(n,d)|$ were determined in~\cite[Proposition 3.6]{AH}
for $d=1,2,\ldots,5$.
We confirmed that the conjectures on $|\CC_4^H(n,6)|$ and $|\CC_4^H(n,7)|$ 
proposed in~\cite[Remark~3.7]{AH} are valid.
\end{rem}

We may assume without loss of generality that
a quaternary $[n,2,d]$ code $C$ with $d(C^\ph)\ge 2$
has generator matrix $G^{(n)}(a)$ given in~\eqref{eq:gmat},
where $a=(a_1,a_2,\ldots,a_d) \in \FF_4^d$.
Since we deal with the case where the minimum weight of $C^{(n)}(a)$ is $d$,
we henceforth assume that $n \ge 2d$ (see Lemma~\ref{lem:Y0}).
We state this explicitly when necessary, but may otherwise omit it.
Let $m_0, m_1, m_\ww$ and $m_{\vv}$ denote the numbers
of indices $i$ with $a_i=0,1,\ww$ and $\vv$, respectively.
We denote the code $C^{(n)}(a)$ by $C(m_0, m_1, m_\ww, m_{\vv})$.
We also denote the weight enumerator of $C(m_0, m_1, m_\ww, m_{\vv})$
by $W(m_0, m_1, m_\ww,m_{\vv})$.
From~\eqref{eq:WE}, we have that
\[
W(m_0, m_1, m_\ww,m_{\vv})=
1+3y^d+ 3y^{n-m_0}+ 3y^{n-m_1}+3y^{n-m_\ww}+3y^{n-m_{\vv}}.
\]

\begin{lem}\label{lem:5-3}
If $\{\{m_0, m_1, m_\ww, m_{\vv}\}\} \ne \{\{m'_0, m'_1, m'_\ww, m'_{\vv}\}\}$,
then
\[
C(m_0, m_1, m_\ww, m_{\vv}) \not\cong  C(m'_0, m'_1, m'_\ww, m'_{\vv}).
\]
\end{lem}
\begin{proof}
Since
$\{\{m_0, m_1, m_\ww, m_{\vv}\}\} \ne \{\{m'_0, m'_1, m'_\ww, m'_{\vv}\}\}$,
we have that
\[
W(m_0, m_1, m_\ww,m_{\vv}) \ne W(m'_0, m'_1, m'_\ww,m'_{\vv}).
\]
The result follows.
\end{proof}

For the following matrix
\[
M=
\left(\begin{array}{cccccccc}
1&1&1&1&0\\
0&1&\ww&\vv&1
\end{array}\right),
\]
we list in Table~\ref{Tab:AM}
the products $AM$ for a certain collection of $11$ $2 \times 2$ matrices $A$.
The set of column permutations induced by these $11$ matrices $A$, 
along with the identity matrix, forms a group isomorphic to the alternating group of degree $4$.
From now on,
let $S_4$ and $A_4$ be the symmetric group and 
the alternating group on $\{0, 1, \omega, \omega^2\}$, respectively.
From the above discussion, we obtain the following:

\begin{lem}\label{lem:5-4}
For any permutation $\sigma \in A_4$, 
\[
C(m_0, m_1, m_\ww,m_{\vv})
\cong 
C(m_{\sigma(0)}, m_{\sigma(1)}, m_{\sigma(\ww)},m_{\sigma(\vv)}).
\]
\end{lem}

\begin{table}[thb]
\caption{Matrices $A$ and $AM$}
\label{Tab:AM}
\centering
\medskip
{\small
\begin{tabular}{c|c||c|c}
\noalign{\hrule height1pt}
$A$ & $AM$ & $A$ & $AM$ \\
\hline
$\left(\begin{array}{cc}
1&0\\
0&\ww
\end{array}\right)$&
$\left(\begin{array}{ccccc}
1&1&1&1&0\\
0&\ww&\vv&1&\ww
\end{array}\right)$
&
$\left(\begin{array}{cc}
1&0\\
0&\vv
\end{array}\right)$&
$\left(\begin{array}{ccccc}
1&1&1&1&0\\
0&\vv&1&\ww&\vv
\end{array}\right)$\\
$\left(\begin{array}{cc}
1&0\\
1&1
\end{array}\right)$&
$\left(\begin{array}{ccccc}
1&1&1&1&0\\
1&0&\vv&\ww&1
\end{array}\right)$&
$\left(\begin{array}{cc}
1&0\\
1&\ww
\end{array}\right)$&
$\left(\begin{array}{ccccc}
1&1&1&1&0\\
1&\vv&\ww&0&\ww
\end{array}\right)$
\\
$\left(\begin{array}{cc}
1&0\\
1&\vv
\end{array}\right)$&
$\left(\begin{array}{ccccc}
1&1&1&1&0\\
1&\ww&0&\vv&\vv
\end{array}\right)$&
$\left(\begin{array}{cc}
1&0\\
\ww&1
\end{array}\right)$&
$\left(\begin{array}{ccccc}
1&1&1&1&0\\
\ww&\vv&0&1&1
\end{array}\right)$
\\
$\left(\begin{array}{cc}
1&0\\
\ww&\ww
\end{array}\right)$&
$\left(\begin{array}{ccccc}
1&1&1&1&0\\
\ww&0&1&\vv&\ww
\end{array}\right)$
&
$\left(\begin{array}{cc}
1&0\\
\ww&\vv
\end{array}\right)$&
$\left(\begin{array}{ccccc}
1&1&1&1&0\\
\ww&1&\vv&0&\vv
\end{array}\right)$
\\
$\left(\begin{array}{cc}
1&0\\
\vv&1
\end{array}\right)$&
$\left(\begin{array}{ccccc}
1&1&1&1&0\\
\vv&\ww&1&0&1
\end{array}\right)$
&
$\left(\begin{array}{cc}
1&0\\
\vv&\ww
\end{array}\right)$&
$\left(\begin{array}{ccccc}
1&1&1&1&0\\
\vv&1&0&\ww&\ww
\end{array}\right)$
\\
$\left(\begin{array}{cc}
1&0\\
\vv&\vv
\end{array}\right)$&
$\left(\begin{array}{ccccc}
1&1&1&1&0\\
\vv&0&\ww&1&\vv
\end{array}\right)$&&\\
\noalign{\hrule height1pt}
\end{tabular}
}
\end{table}

\begin{lem}\label{lem:5-5}
Suppose that $n \ge 2d$ and
\[
\{\{m_0, m_1, m_\omega, m_{\omega^2}\}\} = \{\{m_0', m_1', m_\omega', m_{\omega^2}'\}\}.
\]
If 
$
(m_0, m_1, m_\omega, m_{\omega^2}) \ne (m_{\sigma(0)}', m_{\sigma(1)}', m_{\sigma(\omega)}', m_{\sigma(\omega^2)}')
$
for all permutations $\sigma \in A_4$, then
\[
C(m_0, m_1, m_\omega, m_{\omega^2}) \not\cong C(m_0', m_1', m_\omega', m_{\omega^2}').
\]
\end{lem}

\begin{proof}
Suppose that there exist $i,j$ such that $i\ne j$ and $m_i=m_j$.
Then we have that
\[
(m_0,m_1,m_\omega,m_{\omega^2})
=(m_{(i,j)(0)},m_{(i,j)(1)},m_{(i,j)(\omega)},m_{(i,j)(\omega^2)}).
\]
By the assumption, there exists a permutation $\tau\in S_4\setminus A_4$
such that 
\[
(m_0,m_1,m_\omega,m_{\omega^2})
=(m'_{\tau(0)},m'_{\tau(1)},m'_{\tau(\omega)},m'_{\tau(\omega^2)}).
\]
This gives that
\[
(m_{(i,j)(0)},m_{(i,j)(1)},m_{(i,j)(\omega)},m_{(i,j)(\omega^2)})
=(m'_{\tau(0)},m'_{\tau(1)},m'_{\tau(\omega)},m'_{\tau(\omega^2)}).
\]
Thus, we have that
\[
(m_0,m_1,m_\omega,m_{\omega^2})
=(m'_{(i,j)(\tau(0))},m'_{(i,j)(\tau(1))},m'_{(i,j)(\tau(\omega))},m'_{(i,j)(\tau(\omega^2))}).
\]
This gives that $(i,j)\tau\in A_4$, which is a contradiction.
Hence, $m_0,m_1,m_\omega$ and $m_{\omega^2}$ are all distinct.

Suppose that $C(m_0,m_1,m_\omega,m_{\omega^2})\cong C(m_0',m_1',m_\omega',m_{\omega^2}')$.
Suppose that the two codes
$C(m_0,m_1,m_\omega,m_{\omega^2})$ and 
$C(m_0',m_1',m_\omega',m_{\omega^2}')$ have the following generator matrices:
\begin{align*}
G^{(n)}(a)&=
\left(
\begin{array}{cccccccccccccccccccccccccccc}
1&1&\cdots & 1& 0 & 0 &\cdots & 0\\
a_1&a_2&\cdots & a_{d}&   1&  1& \cdots & 1\\
\end{array}
\right) \text{ and}\\
G^{(n)}(a')&=
\left(
\begin{array}{cccccccccccccccccccccccccccc}
1&1&\cdots & 1& 0 &0 & \cdots & 0\\
a_1'&a_2'&\cdots & a_{d}'&   1&  1& \cdots & 1\\
\end{array}
\right),
\end{align*}
respectively.
Since $C(m_0,m_1,m_\omega,m_{\omega^2})\cong C(m_0',m_1',m_\omega',m_{\omega^2}')$,
there exist a nonsingular matrix $A$ and 
a monomial matrix $M$ such that
\[
AG^{(n)}(a)M=G^{(n)}(a').
\]
Suppose that
\[
A=
\left(
\begin{array}{cccccccccccccccccccccccccccc}
\alpha &\beta \\
\gamma &\delta \\
\end{array}
\right).
\]
Then we have that
\[
AG^{(n)}(a)=
\left(
\begin{array}{cccccccccccccccccccccccccccc}
\alpha+\beta a_1&\alpha+\beta a_2&\cdots & \alpha+\beta a_d & \beta &\beta & \cdots & \beta\\
\gamma+\delta a_1&\gamma+\delta a_2&\cdots & \gamma+\delta a_d& \delta& \delta & \cdots & \delta\\
\end{array}
\right).
\]
We consider columns of $AG^{(n)}(a)$ whose first entry is $0$.
Since $AG^{(n)}(a)M=G^{(n)}(a')$, there exist
$n-d$ such  columns.
Suppose that $n>2d$.  Then since $n-d >d$,
these columns must be $(\beta,\delta)^T$.
Now suppose that $n=2d$.  
If 
\[
a_1=a_2=\cdots=a_d, 
\]
then  these columns must be either
\[
(\alpha+\beta a_1, \gamma+\delta a_1)^T, 
(\alpha+\beta a_2, \gamma+\delta a_2)^T,\dots,
(\alpha+\beta a_d, \gamma+\delta a_d)^T
\]
or $(\beta,\delta)^T$.
Since $m_0,m_1,m_\omega$ and $m_{\omega^2}$ are all distinct,
the following equality
\[
a_1=a_2=\cdots=a_d
\]
cannot occur.
Thus, there exist $i,j$ with $a_i\ne a_j$.
Then these columns must be $(\beta,\delta)^T$.
Consequently, whether $n>2d$ or $n=2d$, every column of $AG^{(n)}(a)$ whose first entry is $0$
must be $(\beta,\delta)^T$.
Hence, we have that
\[
\beta=0.
\]

It follows from the form of $AG^{(n)}(a)$ that $\alpha\ne 0$ and $\delta\ne 0$.
Thus, we have that
\[
AG^{(n)}(a)=
\left(
\begin{array}{cccccccccccccccccccccccccccc}
\alpha &\alpha &\cdots & \alpha & 0 &0 & \cdots & 0\\
\gamma+\delta a_1&\gamma+\delta a_2&\cdots & \gamma+\delta a_d& \delta& \delta & \cdots & \delta\\
\end{array}
\right).
\]
Hence, $M$ has the following form:
\[
M=
\left(
\begin{array}{cc}
M_1& O_1\\
O_2&M_2 \\
\end{array}
\right),
\]
where $M_i$ $(i=1,2)$ are monomial matrices and $O_i$ $(i=1,2)$ are 
the zero matrices of appropriate size.
In addition, all nonzero entries of $M_1$ are $\alpha^{-1}$ and
all nonzero entries of $M_2$ are $\delta^{-1}$.

For $x=(x_1,x_2,\ldots,x_d) \in \FF_4^d$, 
define the following:
\[
N(x)=(n_0, n_1, n_\ww,n_{\vv}),
\]
where 
$n_\mu$ denotes the number of indices $i$ with $x_i=\mu$  for  $\mu=0, 1, \ww$ and $\vv$.
Then we have that
\[
N(x)=
\begin{cases}
(m_0,m_1,m_\omega,m_{\omega^2}) & \text{if }x=a,\\
(m_1,m_0,m_{\omega^2},m_{\omega}) & \text{if }x=a+\1_d,\\
(m_\omega,m_{\omega^2},m_0,m_1) & \text{if }x=a+\omega \1_d,\\
(m_{\omega^2},m_{\omega},m_1,m_0)& \text{if }x=a+\omega^2 \1_d,\\
(m_0,m_{\omega^2},m_1,m_\omega) & \text{if }x=\omega a,\\
(m_0,m_{\omega},m_{\omega^2},m_1) & \text{if }x=\omega^2 a.
\end{cases}
\]
Hence, there exists a permutation $\sigma \in A_4$
with 
\[
(m_0,m_1,m_\omega,m_{\omega^2})=
(m_{\sigma(0)}',m_{\sigma(1)}',m_{\sigma(\omega)}',m_{\sigma(\omega^2)}'),
\]
which is a contradiction.
This completes the proof.
\end{proof}

We determine a necessary and sufficient condition for $C(m_0,m_1,m_\ww,m_{\ww^2})$
to be Hermitian LCD.

\begin{lem}\label{lem:5-6}
$C(m_0,m_1,m_\ww,m_{\ww^2})$ is Hermitian LCD if and only if
\[
d(n-m_0) + m_1^2 + m_\ww^2 
+ m_{\vv}^2 + m_1 m_\ww + m_1 m_{\vv} + m_\ww m_{\vv}
\not\equiv 0  \pmod 2.
\]
\end{lem}
\begin{proof}
For a non-negative integer $t$,
we define $\nu(t) \in \FF_4$ as follows:
$\nu(t)=0$ and $1$ if $t \equiv 0$ and $1 \pmod 2$, respectively.
Then we have that
\begin{equation*}
\begin{aligned}
&|G^{(n)}(a)\overline{G^{(n)}(a)}^T|
\\&=
\left|
\begin{array}{cc}
\nu(d) & \nu(m_1)+\vv \nu(m_\ww)+\ww \nu(m_{\vv})\\
\nu(m_1)+\ww \nu(m_\ww)+\vv \nu(m_{\vv}) & \nu(n-m_0)
\end{array}
\right|
\\&=
\nu(d(n-m_0))
\\&\quad
+
(\nu(m_1)+\vv \nu(m_\ww)+\ww \nu(m_{\vv}))
(\nu(m_1)+\ww \nu(m_\ww)+\vv \nu(m_{\vv}))
\\&=
\nu(d(n-m_0) +m_1^2 + m_\ww^2 
+ m_{\vv}^2 + m_1 m_\ww + m_1 m_{\vv} + m_\ww m_{\vv}).
\end{aligned}
\end{equation*}
The result follows.
\end{proof}

For a non-negative integer $t$, we define the numbers 
$K(t,\le)$, $K(t,<)$, $S(t,\le)$ and $S(t,<)$ as follows:
\begin{equation*}\label{eq:KSL}
\begin{aligned}
K(t,\le)&=|\{(x,y,z,w)\in \mathbb{Z}_{\ge 0}^4\mid x\le y,z\le w, x+y+z+w=t\}|,\\
K(t,<)&=|\{(x,y,z,w)\in \mathbb{Z}_{\ge 0}^4\mid x< y,z< w, x+y+z+w=t\}|,\\
S(t,\le)&=|\{(x,y,z,w)\in \mathbb{Z}_{\ge 0}^4\mid x\le y\le z, x+y+z+w=t\}|\text{ and}\\
S(t,<)&=|\{(x,y,z,w)\in \mathbb{Z}_{\ge 0}^4\mid x< y< z, x+y+z+w=t\}|.\\
\end{aligned}
\end{equation*}
We give several elementary facts about $K(t,\le)$, $K(t,<)$, $S(t,\le)$ and $S(t,<)$.
To do this, for a non-negative integer $t$, we define  the numbers 
$L(t,\le)$ and $L(t,<)$
as follows:
\begin{align*}
L(t,\le)&=|\{(x,y,z)\in \mathbb{Z}_{\ge 0}^3\mid x\le y\le z, x+y+z=t\}|\text{ and}\\
L(t,<)&=|\{(x,y,z)\in \mathbb{Z}_{\ge 0}^3\mid x< y< z, x+y+z=t\}|.
\end{align*}
For convenience, we set $K(t,\le)$, $K(t,<)$, $S(t,\le)$, $S(t,<)$,
$L(t,\le)$ and $L(t,<)$ are $0$ for a negative integer $t$.

\begin{lem}\label{lem:5-7}
For a non-negative integer $t$, 
\begin{align*}
K(2t,\le)& = \frac{(t+1)(t+2)(2t+3)}{6},\\
K(2t+1,\le) &= \frac{(t+1)(t+2)(t+3)}{3}.
\end{align*}
\end{lem}
\begin{proof}
For a non-negative integer $i$, we define the number $f(i, \le)$ as follows:
\[
f(i,\le)=|\{(a,b)\in \mathbb{Z}_{\ge 0}^2\mid a+b=i, a\le b\}|.
\]
It is well known that
\[
f(i, \le)=\left\lfloor \frac{i}{2} \right\rfloor + 1.
\]
It holds that
\[
K(t,\le)
= \sum_{i=0}^{t} f(i,\le)f(t-i,\le).
\]
Therefore, we have that
\begin{align*}
K(2t,\le) &=\sum_{i=0}^{2t}f(i,\le)f(2t-i,\le)\\&
=\sum_{i=0}^{t}f(2i,\le)f(2t-2i,\le)+\sum_{i=0}^{t-1}f(2i+1,\le)f(2t-2i-1,\le)\\&
=\sum_{i=0}^{t}(i+1)(t-i+1)+\sum_{i=0}^{t-1}(i+1)(t-i)\\&
=\sum_{i=0}^{t}(-2i^2+(2t-1)i+2t+1)\\&
= \frac{(t+1)(t+2)(2t+3)}{6}.
\end{align*}

Similarly,  we have that
\begin{align*}
K(2t+1,\le) &=\sum_{i=0}^{2t+1}f(i,\le)f(2t+1-i,\le)\\&
=\sum_{i=0}^{t}f(2i,\le)f(2t+1-2i,\le)+\sum_{i=0}^{t}f(2i+1,\le)f(2t-2i,\le)\\&
=\sum_{i=0}^{t}(i+1)(t-i+1)+\sum_{i=0}^{t}(i+1)(t-i+1)\\&
=2\sum_{i=0}^{t}(-i^2+ti+t+1)\\&
= \frac{(t+1)(t+2)(t+3)}{3}.
\end{align*}
This completes the proof.
\end{proof}

\begin{lem}\label{lem:5-72}
For a non-negative integer $t$, 
\begin{align*}
K(2t,<)& = \frac{t(t+1)(2t+1)}6,\\
K(2t+1,<) &= \frac{t(t+1)(t+2)}3.
\end{align*}
\end{lem}
\begin{proof}
By letting $x=a,y=a+b+1,z=c, w=c+d+1$, we have that
\[
K(t,<)=|\{(a,b,c,d)\in \mathbb{Z}_{\ge 0}^4
\mid 2a+b+2c+d=t-2\}|=K(t-2,\le).
\]
By Lemma~\ref{lem:5-7}, we have that
\begin{align*}
K(2t,<)
&=K(2(t-1),\le)
=\frac{t(t+1)(2t+1)}6,\\
K(2t+1,<)
&=K(2(t-1)+1,\le)
=\frac{t(t+1)(t+2)}3.
\end{align*}
The result follows.
\end{proof}

\begin{lem}\label{lem:5-8}
For a non-negative integer $t$, 
\[
S(t,\le) = \left\lfloor \frac{2t^3+21t^2+66t+72}{72} \right\rfloor.
\]
\end{lem}
\begin{proof}
We first show that
\[
L(t,\le)=\left\lfloor \frac{t^2+6t+12}{12} \right\rfloor.
\]
By letting $x=a,y=a+b,z=a+b+c$, we have that
\[
L(t,\le)=|\{(a,b,c)\in \mathbb{Z}_{\ge 0}^3\mid  3a+2b+c=t\}|.
\]
For a non-negative integer $i$, we define the number $g(i)$ as follows:
\[
g(i)=|\{(b,c)\in \mathbb{Z}_{\ge 0}^2\mid 2b+c=i\}|.
\]
It is well known  that
\[
g(i)=\left\lfloor \frac{i}{2} \right\rfloor + 1.
\]
Thus, we have that
\begin{align*}
L(t,\le) &=\sum_{a=0}^m g(t-3a)\\&
= \sum_{a=0}^m\left(\left\lfloor \frac{t-3a}{2} \right\rfloor + 1\right)\\&
=(m+1)+\sum_{a=0}^m\left\lfloor \frac{t-3a}{2} \right\rfloor,
\end{align*}
where $m=\left\lfloor t/3 \right\rfloor$.
From
$\left\lfloor n/2 \right\rfloor=n/2-(1-(-1)^n)/4$,
we have that
\begin{align*}
\sum_{a=0}^m\left\lfloor \frac{t-3a}{2} \right\rfloor &=
\sum_{a=0}^m\left(\frac{t-3a}{2}-\frac{1-(-1)^{t-3a}}{4}\right)\\&
=\frac{1}{2}\left((m+1)t-\frac{3}{2}m(m+1)\right)-\frac{1}{4}\left(m+1-(-1)^t\sum_{a=0}^m(-1)^a\right)\\&
=\frac{(m+1)(2t-3m-1)}{4}+\frac{\delta_{m,t}}{4},
\end{align*}
where
\[
\delta_{m,t}=
\begin{cases}
(-1)^t & \text{if } m \equiv 0 \pmod 2, \\
0 & \text{if } m \equiv 1 \pmod 2.
\end{cases}
\]
Write $t=3m+r$, where $r \in \{0,1,2\}$.
Then we have that
\begin{align*}
L(t,\le)&=\frac{(m+1)(3m+2r+3)}{4}+\frac{\delta_{m,r}}{4}\\&
=\frac{t^2+6t-r^2+9}{12}+\frac{\delta_{m,r}}{4}\\&
=\frac{t^2+6t}{12}+\frac{-r^2+9+3\delta_{m,r}}{12}.
\end{align*}

\begin{table}[thb]
\caption{$r$, $m$, $\delta_{m,r}$ and $-r^2+9+3\delta_{m,r}$}
\label{Tab:3}
\centering
\medskip
{\small
\begin{tabular}{c|c|c|c|c}
\noalign{\hrule height1pt}
$t$ & $r$ & $m$ & $\delta_{m,r}$ & $-r^2+9+3\delta_{m,r}$ \\ 
\hline
$6s$ & $0$ & $2s$ & $1$ & $12$ \\
$6s+1$ & $1$ & $2s$ & $-1$ & $5$ \\
$6s+2$ & $2$ & $2s$ & $1$ & $8$ \\
$6s+3$ & $0$ & $2s+1$ & $0$ & $9$ \\
$6s+4$ & $1$ & $2s+1$ & $0$ & $8$ \\
$6s+5$ & $2$ & $2s+1$ & $0$ & $5$ \\
\noalign{\hrule height1pt}
\end{tabular}
}
\end{table}

In addition, write $t=6s+i$, where $i \in \{0,1,\ldots,5\}$. 
We list
$r$, $m$, $\delta_{m,r}$ and $-r^2+9+3\delta_{m,r}$ in Table~\ref{Tab:3}.
From the table, we conclude that
\[
L(t,\le)=\left\lfloor \frac{t^2+6t}{12} \right\rfloor+1=\left\lfloor \frac{t^2+6t+12}{12} \right\rfloor.
\]

We next show that
\[
S(t,\le)=\left\lfloor \frac{2t^3+21t^2+66t+72}{72} \right\rfloor.
\]
We have that
\begin{align*}
S(t,\le) &=
\sum_{k=0}^tL(k,\le)\\&
=\sum_{k=0}^t\left(\left\lfloor \frac{k^2+6k}{12} \right\rfloor+1\right)\\&
=\left(\sum_{k=0}^t\left\lfloor \frac{k^2+6k}{12} \right\rfloor\right)+t+1.
\end{align*}
Write $k(k+6)=12m_k+r_k$, where $r_k \in \{0,1,\ldots,11\}$.
Then we have that
\[
r_k=
\begin{cases}
0 & \text{if } k \equiv 0 \pmod 6, \\
7 & \text{if } k \equiv 1 \pmod 6, \\
4 & \text{if } k \equiv 2 \pmod 6, \\
3 & \text{if } k \equiv 3 \pmod 6, \\
4 & \text{if } k \equiv 4 \pmod 6,\\
7 & \text{if } k \equiv 5 \pmod 6,
\end{cases}
\]
since  we have that
\[
k(k+6)=
\begin{cases}
36s^2+36s & \text{if }k=6s,\\ 
36s^2+48s+7 &  \text{if }k=6s+1,\\
36s^2+60s+16 &  \text{if } k=6s+2,\\
36s^2+72s+27 &  \text{if } k=6s+3,\\
36s^2+84s+40 &  \text{if } k=6s+4,\\
36s^2+96s+55 &  \text{if } k=6s+5.
\end{cases}
\]
Here we have that
\begin{align*}
\sum_{k=0}^t\left\lfloor \frac{k^2+6k}{12} \right\rfloor &=
\sum_{k=0}^t\left\lfloor \frac{12m_k+r_k}{12} \right\rfloor\\&
=\sum_{k=0}^tm_k+\sum_{k=0}^t\left\lfloor \frac{r_k}{12} \right\rfloor\\&
=\frac{1}{12}\sum_{k=0}^t(k(k+6)-r_k)\\&
=\frac{1}{12}\sum_{k=0}^tk(k+6)-\frac{1}{12}\sum_{k=0}^tr_k.
\end{align*}
Write $t=6s+u$, where $u \in \{0,1,\ldots,5\}$.
Then we have that
\[
\sum_{k=0}^tr_k=25s+\delta_u,
\]
where
\[
\delta_u=
\begin{cases}
0 & \text{if } u = 0, \\
7 & \text{if } u = 1, \\
11 & \text{if } u = 2, \\
14 & \text{if } u = 3, \\
18 & \text{if } u = 4,\\
25 & \text{if } u = 5.
\end{cases}
\]
Hence, we have that
\begin{align*}
S(t,\le) &=
\frac{1}{12}\sum_{k=0}^tk(k+6)-\frac{1}{12}(25s+\delta_u)+t+1\\&
=\frac{1}{12}\sum_{k=0}^tk(k+6)-\frac{1}{12}\left(25\frac{t-u}{6}+\delta_u\right)+t+1\\&
=\frac{1}{12}\left(\frac{t(t+1)(2t+1)}{6}+6\frac{t(t+1)}{2}\right)+t+1
-\frac{1}{12}\left(25\frac{t-u}{6}+\delta_u\right)\\&
=\frac{(t+1)(2t^2+19t+72)}{72}-\frac{1}{12}\left(25\frac{t-u}{6}+\delta_u\right)\\&
=\frac{2t^3+21t^2+66t}{72}+\frac{72+25u-6\delta_u}{72}.
\end{align*}
Since we have that
\[
72+25u-6\delta_u
=
\begin{cases}
72 & \text{if } u=0,\\
55 & \text{if } u=1,\\
56 & \text{if } u=2,\\
63 & \text{if } u=3,\\
64 & \text{if } u=4,\\
47 & \text{if } u=5,
\end{cases}
\]
we conclude that
\[
S(t,\le)=\left\lfloor \frac{2t^3+21t^2+66t+72}{72} \right\rfloor.
\]
This completes the proof.
\end{proof}

\begin{lem}\label{lem:5-9}
For a non-negative integer $t$, 
\[
S(t,<) =\left\lfloor \frac{2t^3+3t^2-6t+9}{72} \right\rfloor.
\]
\end{lem}
\begin{proof}
It is sufficient to show that
\[
S(t,<) = S(t-3,\le).
\]
By letting $x=a,y=a+b+1,z=a+b+c+2$, we have that
\begin{align*}
L(t,<)=
|\{(a,b,c)\in \mathbb{Z}_{\ge 0}^3\mid 3a+2b+c=t-3\}|
=L(t-3,\le).
\end{align*}
Since $L(t,<)=0$ for $t=0,1,2$,
we have that
\begin{align*}
S(t,<) &=
\sum_{k=0}^tL(k,<)\\&
=\sum_{k=3}^tL(k,<)\\&
=\sum_{k=0}^{t-3}L(k+3,<)\\&
=\sum_{k=0}^{t-3}L(k,\le)\\&
=S(t-3,\le).
\end{align*}
This completes the proof.
\end{proof}

We are now ready to give the proof of Theorem~\ref{thm:mainF4}.
\begin{proof}
Suppose that $n\ge 2d$.
We denote $m_1^2 + m_\ww^2 
+ m_{\vv}^2 + m_1 m_\ww + m_1 m_{\vv} + m_\ww m_{\vv}$
by $q$.
Let
\begin{align*}
N_4^H(n, d,\le) =& 
\left| \left\{ (m_0, m_1, m_\ww, m_{\vv}) \in \mathbb{Z}_{\ge 0}^4 
\mid
\right.\right.
\\&
\left.\left.
\begin{array}{l} 
m_0\le_2 m_1 \le_2 m_\ww \le_2 m_{\vv}, \\ 
m_0,m_1,m_\ww,m_{\ww^2}\le n-d,\\
m_0+m_1+m_\ww+m_{\vv}=d,\\
d(n-m_0) + q \not\equiv 0 \pmod 2
\end{array} \right\} \right|
\end{align*}
and
\begin{align*}
N_4^H(n, d,<) =& 
\left| \left\{ (m_0, m_1, m_\ww, m_{\vv}) \in \mathbb{Z}_{\ge 0}^4 
\mid
\right.\right.
\\&
\left.\left.
\begin{array}{l} 
m_0<_2 m_1 <_2 m_\ww <_2 m_{\vv}, \\
m_0,m_1,m_\ww,m_{\ww^2}\le n-d,\\
m_0+m_1+m_\ww+m_{\vv}=d,\\
d(n-m_0) + q \not\equiv 0 \pmod 2
\end{array} \right\} \right|.
\end{align*}

By Lemma~\ref{lem:5-3}, if
$\{\{m_0,m_1,m_\omega,m_{\omega^2}\}\}\ne \{\{m_0',m_1',m_\omega',m_{\omega^2}'\}\}$,
then we have that
\[
C(m_0,m_1,m_\omega,m_{\omega^2})\not\cong C(m_0',m_1',m_\omega',m_{\omega^2}').
\]
Hence, it suffices to determine the number of 
$\{\{m_0,m_1,m_\omega,m_{\omega^2}\}\}$ such that 
$C(m_0,m_1,m_\omega,m_{\omega^2})$ is a Hermitian LCD code with minimum weight $d$, 
and the number of equivalence classes in
\[
\{C(m_{\sigma(0)},m_{\sigma(1)},m_{\sigma(\omega)},m_{\sigma(\omega^2)})\mid \sigma\in S_4\}
\]
corresponding to $\{\{m_0,m_1,m_\omega,m_{\omega^2}\}\}$.
By Lemmas~\ref{lem:5-4} and~\ref{lem:5-5}, there exists a permutation 
$\sigma \in A_4$ such that
\[
(m_0,m_1,m_\omega,m_{\omega^2})=(m'_{\sigma(0)},m'_{\sigma(1)},m'_{\sigma(\omega)},m'_{\sigma(\omega^2)})
\]
if and only if
\begin{align*}
C(m_0,m_1,m_\omega,m_{\omega^2})\cong C(m'_0,m'_1,m'_\omega,m'_{\omega^2}).
\end{align*}
Let $N(m_0,m_1,m_\omega,m_{\omega^2})$ denote the number of equivalence classes 
in 
\[
\{C(m_{\sigma(0)},m_{\sigma(1)},m_{\sigma(\omega)},m_{\sigma(\omega^2)})\mid \sigma\in S_4\}.
\]
Then we obtain that
\[
N(m_0,m_1,m_\omega,m_{\omega^2})=
\begin{cases}
1 & \text{if there exist } i\neq j \text{ such that } m_i=m_j,\\
2 & \text{if } m_i\neq m_j \text{ for all } i\neq j.
\end{cases}
\]
Therefore, we have that
\begin{equation}\label{eq:CC4}
\begin{aligned}
|\CC_4^H(n,d)|
&=\sum_{(m_0,m_1,m_\omega,m_{\omega^2})\in M}N(m_0,m_1,m_\omega,m_{\omega^2})\\
&=(N_4^H(n, d,\le)-N_4^H(n, d,<))+2N_4^H(n, d,<)\\
&=N_4^H(n, d,\le)+N_4^H(n, d,<),
\end{aligned}
\end{equation}
where
\begin{align*}
M=
\left\{ (m_0, m_1, m_\ww, m_{\vv}) \in \mathbb{Z}_{\ge 0}^4 
\;\middle|\; 
\begin{array}{l} 
m_0\le_2 m_1 \le_2 m_\ww \le_2 m_{\vv}, \\ 
m_0,m_1,m_\ww,m_{\ww^2}\le n-d,\\
m_0+m_1+m_\ww+m_{\vv}=d,\\
d(n-m_0) + q \not\equiv 0 \pmod 2
\end{array} \right\}. 
\end{align*}

We now proceed to express $N_4^H(n, d,\le)$ and $N_4^H(n, d,<)$
in terms of $d$.
Recall that $q=m_1^2 + m_\ww^2 
+ m_{\vv}^2 + m_1 m_\ww + m_1 m_{\vv} + m_\ww m_{\vv}$.
Suppose that
\begin{equation}\label{eq:F4C}
m_0 + m_1 + m_\ww + m_{\ww^2} = d \text{ and }
q\not\equiv d(n-m_0) \pmod 2.
\end{equation}
Let
\[
m_i \equiv r_i \pmod 2
\]
where $r_i \in \{0,1\}$ for $i=0,1,\ww$ and $\ww^2$.
If $m_0 \le_2 m_1 \le_2 m_\ww \le_2 m_{\ww^2}$, then
we have that 
\[
(r_0,r_1,r_\ww,r_{\ww^2})\in
\left\{
\begin{array}{l}
(0,0,0,0),(0,0,0,1),(0,0,1,1),\\
(0,1,1,1),(1,1,1,1)
\end{array}
\right\}.
\]
We determine all $4$-tuples $(m_0, m_1, m_\ww, m_{\ww^2})$ satisfying~\eqref{eq:F4C}.

\begin{itemize}
\item[(i)]
Suppose that $d\equiv 0\pmod 2$.
Then $d(n-m_0) \equiv 0\pmod 2$  holds automatically.
Since $(m_0,m_1,m_\ww,m_{\ww^2})$ satisfies
$m_0 + m_1 + m_\ww + m_{\ww^2} \equiv 0 \pmod 2$ and $q \not\equiv 0\pmod 2$,
we have that 
\[
(r_0,r_1,r_\ww,r_{\ww^2})=(0,0,1,1).
\]
Thus, write $m_0=2x$, $m_1=2y$, $m_\ww=2z+1$ and $m_{\ww^2}=2w+1$.
Since $m_0+m_1+m_\ww+m_{\ww^2}=d$, we have that $x+y+z+w=(d-2)/2$.

We consider the subcase $d=4s$.
Then $x+y+z+w=2s-1$.
Hence, we have that
\begin{align*}
N_4^H(n, 4s,\le) =&\: 
\left| \left\{ (m_0, m_1, m_\ww, m_{\vv}) \in \mathbb{Z}_{\ge 0}^4 
\mid
\right.\right.
\\&
\left.\left.
\begin{array}{l} 
m_0\le_2 m_1 \le_2 m_\ww \le_2 m_{\vv}, \\ 
(r_0, r_1, r_\ww, r_{\ww^2})=(0,0,1,1),\\
m_0+m_1+m_\ww+m_{\vv}=4s\\
\end{array} \right\} \right| \\
=&\:|\{(x, y, z, w) \in \mathbb{Z}_{\ge 0}^4 \mid
\\
&\: x+y+z+w=2s-1, x\le y, z\le w\}| \\
=&\:K(2s-1,\le)
\end{align*}
and
\begin{align*}
N_4^H(n, 4s,<) =&
\left| \left\{ (m_0, m_1, m_\ww, m_{\vv}) \in \mathbb{Z}_{\ge 0}^4 
\mid
\right.\right.
\\&
\left.\left.
\begin{array}{l} 
m_0<_2 m_1 <_2 m_\ww <_2 m_{\vv}, \\ 
(r_0, r_1, r_\ww, r_{\ww^2})=(0,0,1,1),\\
m_0+m_1+m_\ww+m_{\vv}=4s\\
\end{array} \right\} \right| \\
=&\: |\{(x, y, z, w) \in \mathbb{Z}_{\ge 0}^4 
\mid \\ 
&  x+y+z+w=2s-1,  x< y, z< w\}| \\
=&\: K(2s-1,<).
\end{align*}

We next consider the remaining subcase $d=4s+2$.
Then $x+y+z+w=2s$.
Hence, we have that
\begin{align*}
N_4^H(n, 4s+2,\le) =&\:  
\left| \left\{ (m_0, m_1, m_\ww, m_{\vv}) \in \mathbb{Z}_{\ge 0}^4 
\mid
\right.\right.
\\&
\left.\left.
\begin{array}{l} 
m_0\le_2 m_1 \le_2 m_\ww \le_2 m_{\vv}, \\ 
(r_0, r_1, r_\ww, r_{\ww^2})=(0,0,1,1),\\
m_0+m_1+m_\ww+m_{\vv}=4s+2\\
\end{array} \right\} \right| \\
=&\: |\{(x, y, z, w) \in \mathbb{Z}_{\ge 0}^4 
\mid\\ 
&\: x+y+z+w=2s,  x\le y, z\le w\}| \\
=&\: K(2s,\le)
\end{align*}
and
\begin{align*}
N_4^H(n, 4s+2,<) =&\:  
\left| \left\{ (m_0, m_1, m_\ww, m_{\vv}) \in \mathbb{Z}_{\ge 0}^4 
\mid
\right.\right.
\\&
\left.\left.
\begin{array}{l} 
m_0<_2 m_1 <_2 m_\ww <_2 m_{\vv}, \\ 
(r_0, r_1, r_\ww, r_{\ww^2})=(0,0,1,1),\\
m_0+m_1+m_\ww+m_{\vv}=4s+2\\
\end{array} \right\} \right| \\
=&\: |\{(x, y, z, w) \in \mathbb{Z}_{\ge 0}^4 
\mid \\
&\:x+y+z+w=2s, x< y, z< w\}| \\
=&\: K(2s,<).
\end{align*}
From~\eqref{eq:CC4}, we have that
\begin{equation}\label{eq:5-1}
\begin{aligned}
&|\CC_4^H(n,d)|
=
\begin{cases}
K(2s-1,\le)+K(2s-1,<)  &\text{if } d=4s,\\
K(2s,\le)+K(2s,<)  &\text{if } d=4s+2.
\end{cases}
\end{aligned}
\end{equation}

\item[(ii)]
Suppose that $d\equiv 1\pmod 2$.
Then we have that
\[
d(n-m_0)\equiv
\begin{cases}
m_0  \pmod 2&\text{if } n \equiv 0 \pmod 2,\\
1+m_0  \pmod 2&\text{if } n \equiv 1 \pmod 2.
\end{cases}
\]
Since $(m_0,m_1,m_\ww,m_{\ww^2})$ satisfies
$m_0 + m_1 + m_\ww + m_{\ww^2} \equiv 1 \pmod 2$ and $q \not\equiv 
d(n-m_0)\pmod 2$,
we have that
\[
(r_0,r_1,r_\ww,r_{\ww^2})=
\begin{cases}
(0,0,0,1)   &\text{if } n \equiv 0 \pmod 2,\\
(0,1,1,1) &\text{if } n \equiv 1 \pmod 2.
\end{cases}
\]
Since $d\equiv 1\pmod 2$, write $d=2s+1$.

We consider the case $(r_0,r_1,r_\ww,r_{\ww^2})=(0,0,0,1)$.
Thus, write $m_0=2x, m_1=2y, m_\ww=2z$ and $m_{\ww^2}=2w+1$.
Since $m_0+m_1+m_\ww+m_{\ww^2}=2s+1$, we have that $x+y+z+w=s$.
Hence, we obtain that
\begin{align*}
N_4^H(n, 2s+1,\le) =\:&
\left| \left\{ (m_0, m_1, m_\ww, m_{\vv}) \in \mathbb{Z}_{\ge 0}^4 
\mid
\right.\right.
\\&
\left.\left.
\begin{array}{l} 
m_0\le_2 m_1 \le_2 m_\ww \le_2 m_{\vv}, \\ 
(r_0, r_1, r_\ww, r_{\ww^2})=(0,0,0,1),\\
m_0+m_1+m_\ww+m_{\vv}=2s+1\\
\end{array} \right\} \right| \\
=\:&|\{(x, y, z, w) \in \mathbb{Z}_{\ge 0}^4 
\mid \\
&\:  x+y+z+w=s, x\le y\le z\}| \\
=\:&S(s,\le)
\end{align*}
and
\begin{align*}
N_4^H(n, 2s+1,<) = \:&
\left| \left\{ (m_0, m_1, m_\ww, m_{\vv}) \in \mathbb{Z}_{\ge 0}^4 
\mid
\right.\right.
\\&
\left.\left.
\begin{array}{l} 
m_0<_2 m_1 <_2 m_\ww <_2 m_{\vv}, \\ 
(r_0, r_1, r_\ww, r_{\ww^2})=(0,0,0,1),\\
m_0+m_1+m_\ww+m_{\vv}=2s+1\\
\end{array} \right\} \right| \\
=\:&|\{(x, y, z, w) \in \mathbb{Z}_{\ge 0}^4 
\mid \\
&\:  x+y+z+w=s, x< y< z\}| \\
=\:&S(s,<).
\end{align*}
Similarly, for the case $(r_0,r_1,r_\ww,r_{\ww^2})=(0,1,1,1)$, we obtain that
\begin{align*}
N_4^H(n, 2s+1,\le) =  \:&
\left| \left\{ (m_0, m_1, m_\ww, m_{\vv}) \in \mathbb{Z}_{\ge 0}^4 
\mid
\right.\right.
\\&
\left.\left.
\begin{array}{l} 
m_0\le_2 m_1 \le_2 m_\ww \le_2 m_{\vv}, \\ 
(r_0, r_1, r_\ww, r_{\ww^2})=(0,1,1,1),\\
m_0+m_1+m_\ww+m_{\vv}=2s+1\\
\end{array} \right\} \right| \\
= \:&|\{(x, y, z, w) \in \mathbb{Z}_{\ge 0}^4 
\mid \\
&\:  x+y+z+w=s-1, x\le y\le z\}| \\
= \:&S(s-1,\le)
\end{align*}
and
\begin{align*}
N_4^H(n, 2s+1,<) =\:&
\left| \left\{ (m_0, m_1, m_\ww, m_{\vv}) \in \mathbb{Z}_{\ge 0}^4 
\mid
\right.\right.
\\&
\left.\left.
\begin{array}{l} 
m_0<_2 m_1 <_2 m_\ww <_2 m_{\vv}, \\ 
(r_0, r_1, r_\ww, r_{\ww^2})=(0,1,1,1),\\
m_0+m_1+m_\ww+m_{\vv}=2s+1\\
\end{array} \right\} \right| \\
= \:&|\{(x, y, z, w) \in \mathbb{Z}_{\ge 0}^4 
\mid \\
&\: x+y+z+w=s-1,  x< y< z\}| \\
= \:&S(s-1,<).
\end{align*}
From~\eqref{eq:CC4}, we have that
\begin{equation}\label{eq:5-2}
\begin{aligned}
&|\CC_4^H(n,2s+1)|
\\&=
\begin{cases}
S(s,\le)+S(s,<)  &\text{if } n \equiv 0 \pmod 2,\\
S(s-1,\le)+S(s-1,<)  &\text{if } n \equiv 1 \pmod 2.
\end{cases}
\end{aligned}
\end{equation}
\end{itemize}

Finally, combining~\eqref{eq:5-1} and~\eqref{eq:5-2} with 
Lemmas~\ref{lem:5-7}, \ref{lem:5-72}, \ref{lem:5-8} and~\ref{lem:5-9}, 
we obtain the expression claimed in Theorem~\ref{thm:mainF4}.
This completes the proof.
\end{proof}

The argument in this section gives not only $|\CC_4^H(n,d)|$
but also a method for explicitly constructing $\CC_4^H(n,d)$.

\bigskip
\noindent
\textbf{Acknowledgments.}
This work was supported by JSPS KAKENHI Grant Number 23K25784.
The authors would like to thank  Yugo Shimada for helpful discussions.

\bigskip
\noindent
\textbf{Use of AI.}
The authors used Gemini 1.5 Pro in developing Theorem~\ref{thm:mainF3}. 
While the model provided suggestions toward the proofs of
Theorem~\ref{thm:mainF3}, Lemmas~\ref{lem:3-5} and~\ref{lem:3-6},
the authors independently verified the entire argument and rewrote the final proof.


\end{document}